\pdfoutput=1
\documentclass[12pt,a4paper]{article}
\usepackage[margin=25mm]{geometry}
\usepackage[T1]{fontenc}
\usepackage[utf8]{inputenc}
\usepackage{lmodern}
\usepackage{amsmath,amssymb}
\usepackage{newunicodechar}
\newunicodechar{²}{\ensuremath{{}^{2}}}
\newunicodechar{×}{\ensuremath{\times}}
\newunicodechar{π}{\ensuremath{\pi}}
\newunicodechar{µ}{\ensuremath{\mu}}
\newunicodechar{μ}{\ensuremath{\mu}}
\newunicodechar{−}{\ensuremath{-}}
\newunicodechar{±}{\ensuremath{\pm}}
\newunicodechar{≥}{\ensuremath{\geq}}
\newunicodechar{≤}{\ensuremath{\leq}}
\newunicodechar{≈}{\ensuremath{\approx}}
\newunicodechar{ℓ}{\ensuremath{\ell}}
\newunicodechar{θ}{\ensuremath{\theta}}
\newunicodechar{†}{\textdagger}
\usepackage{microtype}
\usepackage{setspace}
\usepackage{booktabs,array,tabularx,longtable,calc}
\usepackage{graphicx}
\usepackage{caption}
\usepackage{pdflscape}
\usepackage{needspace}
\usepackage[round,authoryear]{natbib}
\usepackage{xurl}
\usepackage[hidelinks,unicode]{hyperref}
\hypersetup{pdftitle={The power of simplicity: band power outperforms frozen EEG embeddings in a controlled temporal test},pdfauthor={Marzieh Zare and Samer Zumot}}
\title{The power of simplicity: band power outperforms frozen EEG embeddings in a controlled temporal test}
\author{Marzieh Zare\textsuperscript{1,2,*} and Samer Zumot\textsuperscript{1}\\
\small \textsuperscript{1}NeuroGenis Inc. Toronto, Canada\\
\small \textsuperscript{2}Université Laval, School of Psychology, Quebec City, QC, Canada\\
\small \textsuperscript{*}Corresponding author: \href{mailto:marzieh@neurogenis.ca}{marzieh@neurogenis.ca}}
\date{}
\begin{document}
\maketitle
\begin{abstract}
\noindent\textbf{Objective.} Electroencephalography (EEG) foundation models often encode short windows independently. Can a readout use the resulting sequence of vectors to detect how periods of strong and weak alpha activity cluster over time? We compared frozen embeddings with power measured from the same windows.

\noindent\textbf{Approach.} Each of 96 synthetic families contained 60 four-second EEG-like windows. We arranged the same windows in five orders using a Hurst parameter \(H\) to control alpha-amplitude persistence. REVE, LaBraM and CBraMod encoded each window independently. An external regression predicted \(H\) from lag statistics of the vector sequences or of measured alpha and broadband power. In exploratory analyses of ds004504 (45 participants) and CAUEEG (11 evaluation recordings), we predicted the detrended fluctuation analysis (DFA) exponent of the alpha envelope.

\noindent\textbf{Main results.} The readout predicted \(H\) from the embeddings of all three models. Shuffling the windows removed that accuracy. Held-out \(R^2\) was 0.561 for REVE, 0.514 for CBraMod and 0.391 for LaBraM, compared with 0.650 for measured power. All three paired 95\% intervals favored power. When we pooled windows across families, REVE and LaBraM recovered window alpha power poorly (\(R^2\) of 0.396 and 0.404, against 0.953 for CBraMod), yet REVE ranked first within families (0.935). Across five random initializations, untrained REVE and CBraMod averaged 0.011 and 0.123 on the \(H\) task. Untrained LaBraM ranged from 0.11 to 0.54, leaving the contribution of pretraining unclear. In real EEG, order-free summaries often predicted the DFA exponent. Adding lag features improved none of the six encoder and readout combinations in either full sample.

\noindent\textbf{Significance.} In this controlled test, sequences of frozen vectors retained information about alpha-amplitude persistence. With this readout, held-out \(R^2\) was 14\% to 40\% lower than for measured power. We recommend reporting paired differences from direct measurements, feature recovery within recordings and scores for untrained encoders.
\end{abstract}

\section{Introduction}\label{introduction}

Electroencephalography (EEG) foundation models (FMs) promise representations that are learned once from large collections of recordings and reused for new tasks. An analyst encodes each short window of EEG as a vector and fits a small model to those vectors. The foundation model, pretrained without task labels, stays unchanged, or \emph{frozen}. This is attractive for laboratories with too few recordings to train a large network themselves. LaBraM, REVE and CBraMod use different pretraining and representation designs \citep{jiang2024,elouahidi2025,wang2025}. Other EEG models have explicitly learned from temporal relationships: BENDR combines local features with contextual processing, and Banville et al.~used relative positioning, temporal shuffling and prediction objectives \citep{kostas2021,banville2021}.

A common way to use a frozen model is to encode each short window separately. We ask what an analyst can then learn from the resulting sequence of vectors. Good performance on a downstream task does not answer this. A decoder may use a correlated signal feature, and its own computations may create the temporal summary it predicts \citep{hebart2018,hewitt2019}. Nor need a linear decoder's weights identify the sources of the signal it exploits \citep{haufe2014}. A probe may also compute a property rather than find it. Probe accuracy is therefore read against what the probe could have produced on its own \citep{alain2016,belinkov2022}. Here we fix the extraction and the readout and rearrange the windows.

We call the small statistical model that we fit outside the frozen encoder the \emph{readout}. How it receives the vectors matters. Kept in sequence, one per window, they let the readout compare earlier and later windows. If we average them instead, every rearrangement gives the same mean. That loss of order follows from averaging, not from anything the encoder learned \citep{zaheer2017}. Here the readout receives the sequence. Each encoder still sees one window at a time, so a positive result shows what the readout can extract from local vectors, each describing one window, not that the encoder relates distant windows.

We study the amplitude of alpha-band activity, rather than the speed of its oscillation. The alpha carrier cycles many times per second, but its amplitude envelope can rise and fall over seconds. Two recordings can have the same average alpha power and still differ in whether high-amplitude periods cluster together or alternate with low-amplitude ones. Such envelope fluctuations have been observed over intervals much longer than a single alpha cycle \citep{linkenkaerhansen2001}. This organization is more than an incidental feature of a recording. The exponent that summarizes it tracks brain maturation from childhood into adulthood \citep{smit2011}, and in network models depends on the balance of excitation and inhibition \citep{poil2012}.

That exponent comes from detrended fluctuation analysis (DFA), which summarizes how the envelope is organized across time scales. It removes the envelope's mean, accumulates the deviations, and measures the fluctuation left after a local trend is subtracted from segments of length \(s\). Call that fluctuation \(F(s)\). DFA asks whether
\begin{equation}
F(s) \propto s^{\alpha}
\label{eq:dfa-scaling}
\end{equation}
over the range of \(s\) examined, and reports the exponent \(\alpha\) as the slope of \(\log F(s)\) against \(\log s\) \citep{peng1994,hardstone2012}. Uncorrelated noise gives \(\alpha = 0.5\); \(\alpha > 0.5\) means that deviations of the same sign tend to persist across the scales measured. Section~\ref{real-eeg-target-qualification} gives the estimator used here. The exponent describes the measured envelope over the chosen range of scales, not the carrier frequency or mean alpha power.

The exponent is also a pointed test case for frozen FM pipelines, which are proposed as general-purpose feature extractors for clinical EEG. Some biomarkers, envelope scaling among them, are defined across windows. They depend on what we call the \emph{memory} of the rhythm: whether a strong stretch tends to be followed by another. Encoding short windows separately leaves the encoder no view across them, and averaging their vectors then gives the same result for every ordering. Keeping the vectors in sequence leaves the order available, so whether such a biomarker survives in them, and at what cost against measuring it directly, bears on whether the pipeline is fit for that use.

Spectral and temporal measures are related. A power spectrum also describes temporal variation, and band power mixes oscillatory peaks with a background component unless the two are separated \citep{donoghue2020}, with a result that depends on the estimator \citep{gerster2022}. The spectral slope of the original EEG and the DFA slope of its alpha envelope nevertheless measure different properties. A DFA exponent is also fitted over a finite range of scales, and a straight segment in one recording does not establish long memory, that is, dependence that persists to arbitrarily long lags \citep{maraun2004}.

Feature-level work has begun to ask what EEG FMs expose. \citet{tang2026} examined which features can be recovered and what happens when information is erased from the representations. They used a DFA-style feature computed from the raw waveform over dyadic sample windows, and their intervention acted on the representations. They reported access to temporal and spectral summaries. Our controlled experiment changes the order of the input windows and predicts the parameter governing alpha-amplitude persistence. In real EEG we predict the measured DFA exponent of the alpha envelope.

Untrained encoders are an established control for language representations \citep{wieting2019,zhang2018}, and \citet{jeon2026} recently applied random-initialization and band-power controls to EEG foundation models on downstream tasks. We use both controls on a different question: a temporal-order target for which window content is held fixed. Our contribution is therefore an evaluation method, not a new encoder or a performance gain.

Prediction alone cannot show that order was used, because a feature that ignores order might still correlate with the target. We therefore rearrange windows while keeping their contents fixed. As in surrogate-signal analysis, the interpretation depends on what a rearrangement preserves and changes \citep{schreiber2000}. Language modeling has used the same control: removing word order during pretraining cost less than expected \citep{sinha2021}.

In each synthetic family we arranged the same 60 four-second EEG-like windows in five orders. The generating parameter, \(H\), governs how strongly high and low alpha amplitudes persist. Every order contains the same windows and therefore the same collection of local vectors. Only their arrangement can help distinguish the five values of \(H\). Our readout measures this arrangement through relationships between windows at fixed time lags. We predict \(H\) because DFA estimated from just 60 window amplitudes tracked it too loosely to serve as the target (Section~\ref{generator-qualification-and-disclosed-narrowing}).

We first asked how well a temporal readout could recover \(H\) from frozen vectors. It succeeded with all three encoders, and shuffling the windows removed that accuracy (Sections~\ref{synthetic-results} and~\ref{order-results}). We then compared the vectors with alpha and broadband power measured directly from the same windows. Power scored higher in every paired comparison (Section~\ref{power-results}). To understand the differences, we measured how much window power the vectors retained and repeated the experiment with untrained encoders (Sections~\ref{recovery-results} and~\ref{randinit-results}).

Finally, we asked whether adding window order improved prediction of the measured DFA exponent in real EEG. Summaries that ignored order often predicted the exponent, and adding lag features improved no encoder's score in either full sample (Section~\ref{real-results}). Differences between participants can therefore support prediction even when a readout ignores window order. Both cohorts passed the stability checks but fell short of the prespecified sample sizes for confirmatory analysis, so these exploratory results leave open the possibility of a gain in larger samples.

\section{Methods}\label{methods}

\begin{figure}[tbp]
\centering
\includegraphics[width=\textwidth]{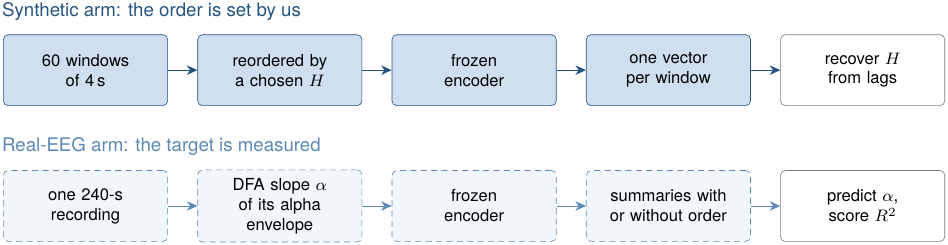}
\caption{\textbf{Study design.} The two arms share the encoders and differ in how the target is defined.}\label{fig:overview}
\end{figure}

We run two analyses with different targets and different standards of evidence. In the synthetic arm, we fix a set of windows in each family, order them under five \(H\) values, encode each window, and predict \(H\) from the resulting vectors. In the real-EEG arm, we first test whether a measured DFA target is stable and available in enough recordings to support a claim, and then compare predictions from summaries with and without window order. Figure~\ref{fig:overview} sets out both arms, Figure~\ref{fig:synthetic} details the synthetic arm, and Figure~\ref{fig:real} shows how the real target is measured.

\subsection{Study organization and analysis status}\label{study-organization-and-analysis-status}

We fixed the generator, window orders, data splits, readout and inferential rules before inspecting any model outcome. We recorded these specifications locally without public preregistration.

The real-EEG arm is exploratory. Its eligibility rule, target and readout were fixed before any predictor was fitted. Both cohorts used for prediction, ds004504 and CAUEEG, are independently collected clinical EEG datasets, analyzed here with the same 19-channel montage. No clinical classification or diagnostic association is reported, and Section~\ref{real-prediction-methods} states what the provider's evaluation split does and does not guarantee.

\subsection{Frozen encoders and the common representation}\label{frozen-encoders-and-comparable-representation-objects}

\paragraph{Extraction.} REVE, LaBraM and CBraMod each received 60 independent 4-s calls per family, with no recurrent state or context passing between calls. Each model's native channel and token outputs were averaged across the channel axis and the within-window token axis. This gave a single vector per window: 512 dimensions for REVE and 200 for LaBraM and CBraMod. CBraMod's patch embedding adds a linear projection of each patch's Fourier magnitude spectrum \citep{wang2025}, so even untrained it receives a spectral representation. REVE's four 1-s patches, spaced 0.9 s apart, cover the first 3.7 s of each window. Every analysis below works from that 60-step trajectory of vectors, not from a recording-level classification head.

\paragraph{Input transforms.} The same physical windows were used across models, but each adapter applied its own input transformation and token grid, and returned 4 tokens per window, spaced 1 s apart for LaBraM and CBraMod and 0.9 s apart for REVE; LaBraM's token grid was adapted to span the full 4 s. The pretrained weights were the public Hugging Face checkpoints brain-bzh/reve-base, braindecode/labram-pretrained and weighting666/CBraMod. REVE's authors describe z-scoring with statistics computed across recording sessions and clipping at 15 standard deviations \citep{elouahidi2025}; our adapter standardizes each window and channel in the synthetic arm, and each channel over each 240-s recording, with the same clipping, in the real-EEG arm. In the synthetic arm, REVE scored similarly with per-window and family-level standardization (\(R^2\) of 0.561 and 0.568, respectively). LaBraM and CBraMod received microvolts divided by 100, as their released code does (\url{https://github.com/935963004/LaBraM}, \url{https://github.com/wjq-learning/CBraMod}). Harmonized sources and a common temporal unit therefore do not make the encoders' input normalization or their geometries identical.

\paragraph{Common representation.} The shared 60-step format lets us apply the same readout without claiming that the models encode EEG in the same way. Two reductions precede the readout and each loses information: averaging over channels and tokens removes explicit topography, and principal component analysis (PCA), fitted on training data, then takes every vector down to 8 dimensions. That projection makes the later lag-feature calculation the same size across models. It does not match their capacity, training history or input normalization. It could also discard a direction that carries this structure. A failure to predict it would therefore apply to this extraction and this readout, not to every use of the representation. A matched untrained version of each encoder is tested in Section~\ref{randinit-results}.

\paragraph{Equivalence checks.} Because each window is encoded independently, reordering cached local vectors is equivalent to re-encoding reordered input, and every intervention below exploits that equivalence instead of calling the encoders again. All models passed this check at batch size 1 on separate families held out of the analysis. At batch size 4, used in the real-EEG arm, it remained exact for REVE and LaBraM, and CBraMod differed only by rounding error. For LaBraM and CBraMod these checks used microvolt input without the division by 100.

\subsection{Synthetic families and order-only manipulation}\label{synthetic-families-and-order-only-manipulation}

\begin{figure}[tbp]
\centering
\includegraphics[width=\textwidth]{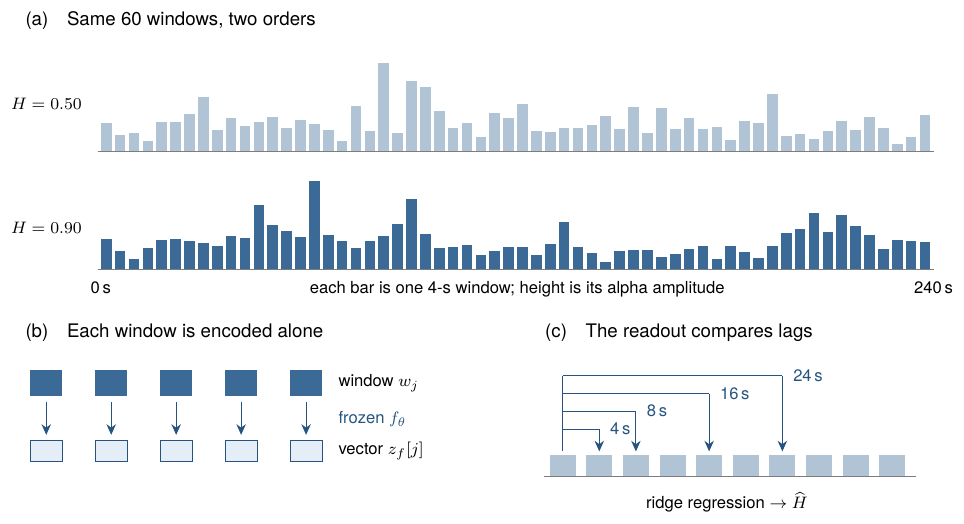}
\caption{\textbf{The synthetic test.} The same 60 windows in two orders, encoded one at a time and read out across lags.}\label{fig:synthetic}
\end{figure}

To isolate the contribution of window order, we need conditions that differ in order and in nothing else. Ordinary simulation does not give this: regenerating a signal with a new envelope parameter also changes the amplitude distribution, the signal-to-noise ratio and the local waveforms, and a readout may use any of them. Surrogate-data methods meet the same difficulty by preserving stated properties and destroying others \citep{schreiber1998,schreiber2000}, and probing work uses control tasks built so that success would implicate the probe \citep{hewitt2019}. We apply that logic at the level of the window. Within a family we fix a library of windows and vary only their order, so input content is identical across conditions by construction (Figure~\ref{fig:synthetic}).

\paragraph{Window library.} Each of 96 independent families supplied one such library: 60 4-s windows of 19 channels (international 10--20 system; \citealp{klem1999}) sampled at 200 Hz, so 19 × 800 samples per window. Signals combined a 1--45-Hz colored background with one or three alpha sources, using nonuniform scalp topographies and sample-wise common-average reference, and a family-specific lognormal multiset specified the 60 positive alpha-amplitude levels. Within a window each alpha source is a constant-amplitude sinusoid with a random phase, and background noise is drawn independently for each window. The envelope is therefore piecewise constant, and per-window power is close to a sufficient summary of the manipulated variable, which favors a power comparator, a benchmark prediction built from power measured directly in the windows, and limits transfer to continuous EEG.

\paragraph{Signal settings and statistical units.} The grid of signal settings exists so that generalization is tested across acquisition-like variation rather than within a single setting. It crossed carrier frequency \{8, 10, 12\} Hz, alpha/background root-mean-square ratio \{2, 4\}, background spectral exponent \{0, 1.5\}, and alpha spatial rank \{1, 3\}, yielding 24 cells. Each cell contained four independent families crossing background root-mean-square \{10, 30\} µV with envelope log-standard deviation \{0.20, 0.45\}. The experiment therefore contained 480 \(H\)-specific trajectories, but 96 independent statistical units. Sequences from one family, and the windows, channels, tokens and intervention draws inside them, were never treated as independent observations.

\paragraph{Ordering by \(H\).} For each \(H\) in \{0.50, 0.60, 0.70, 0.80, 0.90\}, a length-60 fractional Gaussian-noise driver was generated by the Davies--Harte construction \citep{davies1987}. Successive values of the driver are more alike the larger \(H\) is, and independent at \(H = 0.5\). The driver's ranks then assigned the fixed amplitude levels to temporal positions, and the corresponding windows formed a 240-s trajectory. For example, at \(H\) = 0.9 a family's high-amplitude windows tend to fall in long runs, and at \(H\) = 0.5 the same windows are scattered. In the family shown in Figure~\ref{fig:synthetic}, the correlation between neighboring windows is 0.00 at \(H\) = 0.50 and 0.46 at \(H\) = 0.90, with medians of \(-0.02\) and 0.47 across all 96 families.

\paragraph{What stays fixed.} The five sequences within a family contained precisely the same windows, so their amplitude levels, local vectors and mean-pooled vector were identical. If \(z_f[j]\) denotes the local vector for window \(j\) of the family's library and \(\pi_{f,H}\) its \(H\)-specific ordering, the trajectory was
\begin{equation}
Z_{f,H}(t) = z_f\!\left[\pi_{f,H}(t)\right], \qquad t = 1,\dots,60 .
\label{eq:traj}
\end{equation}
Because \(\pi_{f,H}\) is a bijection on \(\{1,\dots,60\}\), the multiset \(\{Z_{f,H}(t)\}_{t}\) is the same for every \(H\), and so is any function of that multiset alone. In particular \(\operatorname{mean}_t Z_{f,H}(t) = \operatorname{mean}_j z_f[j]\) whatever \(H\) is. A pooled vector therefore cannot distinguish the five sequences. Our readout can distinguish them only through lag-dependent second-order structure, which we measure using autocovariances and semivariances.

\subsection{Generator checks and the choice of target}\label{generator-qualification-and-disclosed-narrowing}

Before any model was involved, the synthetic data had to show that order could be recovered from it at all.

\paragraph{Integrity checks.} Before extracting model features, we checked that windows were reused exactly within each family and that splits did not overlap, and controls that used only the background noise or only the signal settings reached held-out R² of −0.005 and 0.

\paragraph{Amplitude reference.} Before synthesizing EEG, we also applied the same readout to the generator's noise-free log amplitude sequence, with the same four lags, 96 families and outer folds. Even without EEG noise, different values of \(H\) can produce similar lag statistics in sequences of only 60 windows. The amplitude reference measures how well this readout recovers \(H\) under those conditions.

\paragraph{Choice of target.} We predict the generating \(H\) rather than a DFA estimate because DFA measured on only 60 window amplitudes did not track \(H\) closely enough to serve as ground truth: their Spearman correlation was 0.6765, below the minimum of 0.80 that we set by convention before running any encoder. The synthetic results therefore concern the parameter used to generate window order, not a DFA exponent measured from the resulting EEG.

\paragraph{Rejected generator.} A second, spectral-synthesis generator was also tested. Its amplitude reference recovered \(H\) with a Spearman correlation of 0.735, below the same 0.80 minimum, so it was not used with the encoders and the analysis uses the Davies--Harte rank-order generator alone. Results therefore say nothing about generality across generators.

\subsection{Readout, grouping and generalization}\label{readout-grouping-and-generalization}

The readout is the statistical model that turns the sequence of window vectors into a prediction of \(H\).

\paragraph{Folds.} Four outer folds held out complete signal-setting cells. We split the 24 signal settings into four folds of six by a fixed rule, which needs no random seed: the fold index is \((2c + r + 2b + s) \bmod 4\), where \(c\), \(r\), \(b\) and \(s\) are the level indices of carrier frequency, amplitude ratio, background exponent and spatial rank. Each fold has equal numbers of each carrier frequency, amplitude ratio and spatial rank; background spectral exponent is nearly balanced. Within a fold, amplitude ratio and spatial rank vary together. All five sequences and every derived intervention from a family stayed in the same fold. Generalization therefore concerned held-out combinations within the fixed signal grid, not unseen clinical populations.

\paragraph{Lag features.} Using training-family windows only, we standardized each vector dimension and fitted an unwhitened PCA with 8 components. For each component, we calculated two statistics at lags of 1, 2, 4 and 6 windows, or 4, 8, 16 and 24 s: a normalized autocovariance, which measures how values at separated windows vary together, and a normalized semivariance, which measures their squared difference. For a component \(x\) of length \(T\) = 60 with mean \(\mu\) and variance \(v\), the first is the mean of \((x_t-\mu)(x_{t+\ell}-\mu)\) over the \(T-\ell\) available pairs at lag \(\ell\), divided by \(v\), and the second is the mean of \((x_{t+\ell}-x_t)^2\) over the same pairs, divided by \(2v\). This gave 64 features, some of them redundant, because the two statistics are built from the same pairs of windows and the same variance. The lag calculations are nonlinear functions of the ordered embeddings, and they ignore direction: reversing a sequence leaves them unchanged.

\paragraph{Regression.} After scaling features within the training fold, ridge regression predicted \(H\). Its penalty was selected from \{0.001, 0.01, 0.1, 1, 10, 100, 1000\} by 5-fold, family-grouped inner cross-validation minimizing squared error. All transformations and tuning used training data only, which avoids evaluating a model on the data used to tune it \citep{varma2006}. The tested system is therefore a temporal readout of local vectors, not a linear regression on one pooled vector.

\paragraph{Prediction.} Each of the 480 sequences (96 families at five values of \(H\)) was predicted once, by a readout fitted on ordered windows from the other folds. The external temporal readout is part of the evaluated system: a positive result cannot be attributed to long-context computation inside the FM.

\subsection{Interventions and estimands}\label{interventions-and-estimands}

The readout was fitted once to windows in their generated order. Its predictions were then examined under controlled changes to that order.

\paragraph{Order interventions.} Each intervention altered only the order of the windows; window contents and local vectors were unchanged. The primary intervention comprised 32 permutations of the 4-s windows per family, in which no window retained its original position and no two consecutive windows remained consecutive in the same direction. The same permutation draws were shared across the five sequences and three models. It tests whether the prediction depends on order.

Four controls and sensitivity analyses accompanied it. Permuting 8-s or 16-s blocks preserves the order within each block and so shows the effect of keeping local order. Reversing the sequence verifies an invariance of the lag features, not a biological mechanism. All 59 nonzero circular shifts assess sensitivity to the starting point. In these three, as in the primary intervention, the readout fitted to ordered windows was applied without refitting. Finally, 32 separately refitted pipelines estimated how much can still be predicted from permuted sequences. The block-size and refitted-shuffle results are descriptive rather than additional confirmatory analyses.

\paragraph{Estimands.} Three quantities were estimated for each model. The first, informativeness (\(I\)), is 1 minus the ratio of the ordered prediction's squared error to that of always predicting the training mean, on the same held-out rows. Because all five sequences in a family hold the same windows, a value above zero requires the readout to use lag-dependent second-order structure.

The second, order contribution (\(O\)), measures the increase in squared error after rearrangement, divided by the same training-mean error. We average squared errors across permutation draws. Equivalently, \(O\) is ordered \(R^2\) minus shuffled \(R^2\). When shuffled predictions perform worse than the training mean, their \(R^2\) is negative and the difference can exceed 1.

The third, specificity (\(S\)), is the least-squares slope, with intercept, of the ordered-minus-permuted prediction difference against \(H\) − 0.5 over held-out rows. Equivalently, \(S\) is the difference between the slopes of ordered and mean permuted predictions on \(H\). If shuffling shifts predictions by the same amount at every \(H\), then \(S = 0\).

The three estimands share information. Because \(H\) affects the lag statistics used for prediction, an accurate ordered readout will usually also show large \(O\) and positive \(S\). None of them establishes selective disruption of long memory, since an \(H\)-dependent response to distribution shift remains possible.

\paragraph{Direct-measurement comparator.} The same readout was applied to power measured directly from the windows, without an encoder. For each 4-s window, log alpha and log broadband power were computed per channel from a Hann periodogram and averaged over the 19 channels, and the two resulting series supplied 16 lag features. The synthetic protocol prespecified this comparator's features, estimands and inference. We ran it after the primary encoder analyses, using the same 5,000 bootstrap resamples of families and the same 9,999 label permutations as the models. Model-minus-comparator differences are therefore paired on identical resamples and carry 2-sided 95\% basic intervals.

\paragraph{Recovery of window power from the vectors.} For each encoder, each window's measured log alpha and log broadband power were predicted from that window's own vector, with the same four outer folds, training-only standardization and 8-component projection as the readout. We scored the same held-out predictions two ways. Pooled \(R^2\) uses each fold's training mean as the baseline. For within-family \(R^2\), we centered measured and predicted power separately within each family and used the variation around the measured family means as the denominator. This removes differences in level that the lag features discard. We also fitted the full vector with ridge regression, to see what the 8-component projection loses, and refitted on shuffled labels as a negative control. This diagnostic is not part of the primary synthetic protocol. It measures linear access to the two series the comparator uses; nonlinear access could be greater.

\paragraph{Random-weight control.} To isolate the contribution of pretraining, the synthetic arm was repeated with randomly initialized weights and no other change. Each random encoder was built from its own architecture's constructor under a fixed seed. Before extraction, every parameter that the forward pass reads was checked to differ from the pretrained checkpoint. The pretrained encoders, run through the same path with matching window permutations, reproduced the stored vectors and primary scores.

\paragraph{Additional analyses.} Three further analyses, each with a protocol written before it was run, vary the number of components (k = 4, 8, 16, 32 and 64), give encoders and power equal numbers of features, and remove REVE's per-window standardization. None of the comparator, the power-recovery analysis, the random-weight control or these three analyses changes the primary estimates.

\subsection{Uncertainty, decision rules and reported scope}\label{uncertainty-decision-rules-and-reported-scope}

\paragraph{Resampling and confidence bounds.} Uncertainty was estimated from 5,000 bootstrap replicates that resampled whole families within each of the 24 signal-setting cells, because the five sequences of a family share the same windows. We refitted the entire readout in each replicate, keeping test families out of preprocessing and penalty selection. All copies of a resampled family stayed together in the same inner cross-validation fold. The same resamples served all models and conditions. These bounds take the basic-bootstrap form, which reflects the resampling distribution through the observed estimate, and the \(H\) = 0.5 check uses a 2-sided 90\% interval of this kind.

\paragraph{Significance tests and multiplicity.} For informativeness, \(H\) labels were permuted within each family 9,999 times, with supervised selection and fitting repeated each time. These p-values count the observed labels as one of the permutations, so they cannot be zero \citep{phipson2010}. For order contribution and specificity, p-values came from recentered bootstrap distributions, which were not calibrated against a distribution with no effect.
For each model, the intersection--union p-value was the maximum of the three, with Holm correction across the three models \citep{holm1979}. Order contribution carries an additional, more conservative 1-sided 98.75\% bound (Table~\ref{tab:results-1}).

\paragraph{Decision rule.} A model passed only if it met all five of the following conditions. Three ask whether there is a signal that depends on order: informativeness \(I \geq 0.10\), order contribution \(O \geq 0.05\) and specificity \(S > 0\). Two ask whether the readout stays quiet where it should. With no persistence (\(H = 0.5\)), the mean difference between ordered and rearranged predictions had to lie within \(\pm 0.03\) \(H\) units, 0.3 of the spacing between \(H\) levels, and under reversal and circular shifts R² could change by at most 0.02 in absolute value.

Each condition also had to survive uncertainty. The 1-sided lower bounds had to be above 0 for \(I\) (95\%) and \(O\) (95\% and 98.75\%), \(S\) had to remain above 0 after multiplicity adjustment, and the whole 90\% interval at \(H = 0.5\) had to lie inside the margin. The intersection--union p-value, the largest of those for \(I\), \(O\) and \(S\), had to be at most 0.05 after Holm correction across the three models. The conditions were fixed before any model result was inspected. They are operational design thresholds, set by convention, and not universal definitions of long memory; the informativeness and order-contribution estimates exceed theirs several times over. Table~\ref{tab:results-1} reports the observed intervals so that a stricter margin can be applied.

\paragraph{Reported scope.} Before inspecting model outcomes, we narrowed the 18 planned pipelines to three primary temporal readouts because of computing limits. This excluded BIOT-core16, which used a subset of channels, and 14 auxiliary pipelines. The subsequent measured-power comparison fell outside the primary decision rule. Equivalence at \(H\) = 0.5 was assessed for each model across families, not within each signal setting. For the amplitude reference, only point estimates and the \(H\) = 0.5 interval were computed.

\begin{figure}[!ht]
\centering
\includegraphics[width=0.70\textwidth]{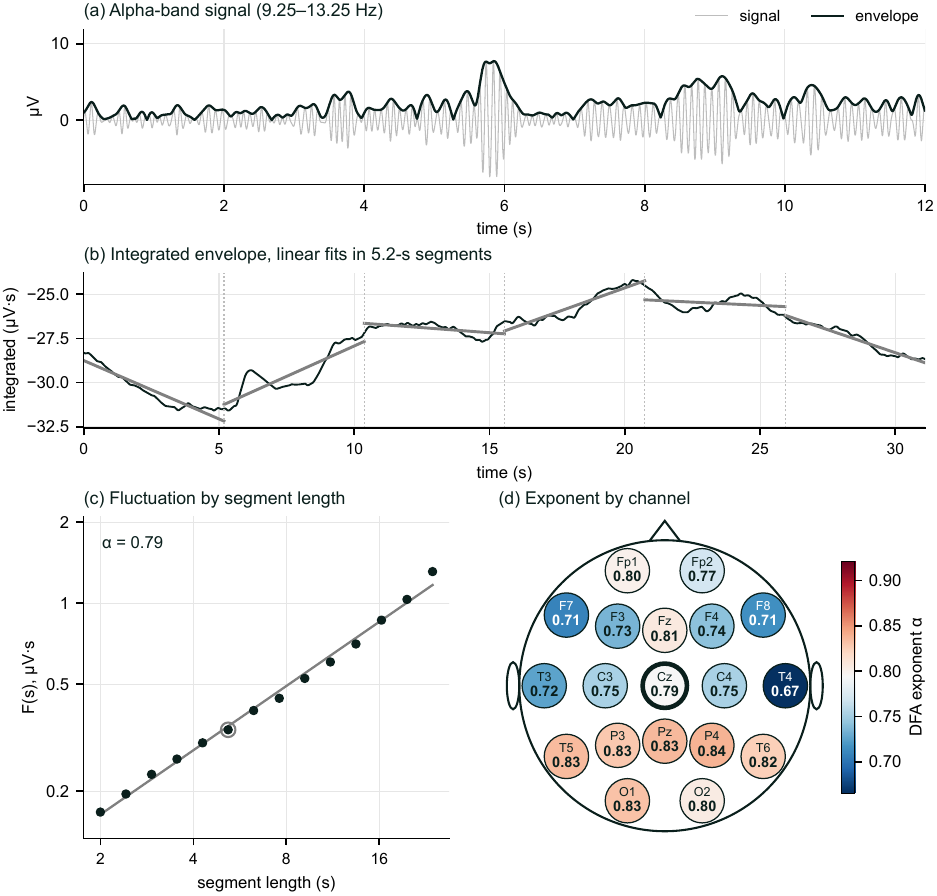}
\caption{\textbf{Measuring the real-EEG target.} One ds004504 recording with the median target; in (d), colour shows values below (blue) or above (red) that of the median channel, Cz (bold ring). Panel (b) shows one segment length without the 50\% overlap used in estimation.}\label{fig:real}
\end{figure}

\subsection{Real-EEG target, samples and readouts}\label{real-eeg-target-qualification}\label{real-prediction-methods}\label{real-streams-and-views}\label{real-readouts-and-metrics}\label{real-null-and-adjustment}

In six recordings set aside for development, we found no way to rearrange EEG windows that satisfied our criteria for plausible joins. We therefore compared summaries with and without window order in the original, unaltered sequences. The target in this exploratory analysis was the measured alpha-envelope DFA exponent.

\paragraph{Preprocessing.} Recordings were brought to 200 Hz and filtered forward and backward with a notch at the mains frequency (quality factor 30; CAUEEG 60 Hz, ds004504 and BrainLat 50 Hz) and a Butterworth bandpass of 1--45 Hz (prototype order 4). Samples were masked when nonfinite, when amplitude deviated from the channel median by more than 8 robust standard deviations (estimated from the median absolute deviation), or when the first difference deviated by more than 10. Each rejection was widened by 0.25 s on either side and linearly interpolated before common-average referencing. We applied no ocular, muscle or independent-component correction and no bad-channel rejection. The providers' own processing differs between cohorts \citep{kim2023,miltiadous2023,prado2023}, and CAUEEG recordings were not screened for eyes-open or photic-stimulation periods.

\paragraph{Target.} For each recording in three cohorts (CAUEEG, ds004504, BrainLat) we took the first 250 s, kept 19 shared channels, and measured the alpha-envelope DFA exponent: the Hilbert envelope in a nominal 4-Hz band placed on the posterior spectral peak, with its lower edge limited to 6--10 Hz, DFA-1 over 14 scales from 2 to 23.8 s, and the median slope over at least 15 valid channels (Figure~\ref{fig:real}). A segment here is a fitting interval inside DFA, distinct from the 4-s window that an encoder sees. The longest segment spans a tenth of the record, so the exponent describes variation over seconds. Predictors come from the same 240 s as the target.

The posterior peak was estimated from at least three of P3, P4, O1, O2 and Pz, each at least 80\% clean, using Welch spectra (4-s Hann windows, 50\% overlap). The median posterior spectrum was compared with a log--log linear background fitted at 2--30 Hz, excluding 7--14 Hz. The peak in 7.5--12.5 Hz had to reach twice the background at an interior frequency, and the lower edge of the band was the peak frequency minus 2 Hz. The envelope was the absolute value of the Hilbert transform after a forward and backward Hamming-window FIR bandpass, with 1 s removed from each end. DFA used 14 logarithmically spaced scales, 50\% overlapping segments, linear detrending and only segments at least 95\% clean. Following \citet{hardstone2012}, we took the arithmetic mean of the segment root-mean-square residuals at each scale. A scale needed at least 8 segments, and a channel at least 12 valid scales reaching below 2.5 s and above 20 s.

\paragraph{Eligibility.} The 2\% masking rule applied to channels used to select the posterior peak or estimate a DFA slope. We retained 81 CAUEEG records, 45 ds004504 participants and 69 BrainLat participants, against prespecified minima of 400, 50 and 50. In 39 of the 76 CAUEEG records used in prediction (34 training, 5 evaluation), Fp1 and Fp2 did not pass the numerical criteria, so the target omits them while the predictors include all 19 channels. The other 37 records also meet the 2\% rule on all 19 channels (the strict-mask subset), which therefore differs in target channel set as well as in masking. Split-half agreement, over scales of 2--11.11 s, required an intraclass correlation, ICC(A,1), of at least 0.60, a lower 95\% limit of at least 0.40 and a median absolute half difference of at most 0.10. All three cohorts met the difference limit. CAUEEG and ds004504 also met the ICC limits (0.815 and 0.633; lower limits 0.708 and 0.465). Only BrainLat reached its count minimum, and it failed the ICC limits (0.334, lower limit 0.130; 0.464 and 0.205 at its two sites). No cohort passed both the count and stability requirements.

\paragraph{Cohort attrition.} We screened the 770 of 1,379 CAUEEG recordings labeled normal or dementia. We excluded other labels, including mild cognitive impairment. Among the 770 candidates, 545 exceeded the masking threshold, 134 had a weak or boundary alpha peak and 10 failed numerical criteria. Of 88 ds004504 participants, 23 had a weak or boundary peak, 18 exceeded the masking threshold, one lacked sufficient posterior coverage and one failed numerical criteria. Of 79 BrainLat participants, seven had a weak or boundary peak, two lacked the required 250~s and one exceeded the masking threshold.

\paragraph{Target sensitivity.} Replacing the individualized band with a fixed 8--13-Hz band, or raising the lower scale bound to 5 s, left the target largely unchanged (Spearman correlation at least 0.91 in every cohort).

\paragraph{Predictors and readouts.} We predicted the exponent in ds004504 (45 participants) and in the CAUEEG evaluation records (11), separately within each cohort. Each encoder embedded 60 4-s windows as in the synthetic arm, and was compared with 114 simple-signal descriptors (log band power in five bands plus log variance per channel) and 19 artifact-mask fractions (each channel's share of originally unclean samples). Each stream was read out through six views, that is, six summaries of a recording's series of window vectors: window means; a bag of means and standard deviations that discards order; the bag plus lagged autocovariance and semivariance at 4, 8, 16 and 24 s; and three shuffled versions of that ordered view. With ridge and kernel ridge readouts this gives 60 pipelines (combinations of feature stream, view and readout) per population. The five bands were delta (1--4 Hz), theta (4--8 Hz), alpha (8--13 Hz), beta (13--30 Hz) and low gamma (30--45 Hz). Each stream was reduced to 8 principal components fitted on training windows, after channel averaging for the encoders but not for the signal and mask streams, so the ordered view had 80 features. Both readouts selected penalties from \{0.1, 1, 10, 100, 1000\} by 3-fold inner cross-validation, with kernel ridge using a radial basis function of width \(\gamma = 1/d\) for \(d\) features. Preprocessing was refitted on training records in every inner and outer fit. We also repeated the REVE analysis with per-window standardization.

\paragraph{Evaluation and tests.} ds004504 used five participant-disjoint folds, assigned by hashed identifier, and pooled all 45 out-of-fold predictions. CAUEEG used its provider-defined evaluation split, whose records (11 in all) cannot be confirmed as unique people, so its results are descriptive. It had 65 training records, after excluding 5 that overlapped the evaluation set. The strict-mask sensitivity extended the 2\% rule to all 19 channels and refitted every pipeline. Neither cohort appears among the reported pretraining datasets of the three encoders; REVE names 55 of its 56 OpenNeuro datasets, leaving one unidentified. We also refitted every pipeline on 1,000 label shuffles per population (CAUEEG: training targets only) and refitted each ordered pipeline on 200 window shuffles.

\paragraph{Aperiodic exponent.} An EEG power spectrum has a smooth background that falls with frequency, on which rhythms such as alpha appear as peaks. The steepness of that background is the aperiodic exponent \citep{donoghue2020}. It is not the DFA exponent, but the two correlated in ds004504 (\(r\) = −0.507) and CAUEEG (\(r\) = −0.453 across all 81 eligible records, including five excluded from prediction), so a readout could predict one through the other. To ask whether the encoders add anything beyond it, we added it to the order-free summaries of each encoder and of the simple-signal descriptors, and compared the two with ridge regression. We call these the adjusted comparisons. We estimated the exponent as the negative slope of log power against log frequency over 2--30 Hz, excluding 7--14 Hz and the individualized alpha band widened by 1 Hz. Intervals for the ds004504 differences resample participants 10,000 times with predictions held fixed, so they omit uncertainty from refitting.

\subsection{Reproducibility}\label{reproducibility-and-assistance}

Reproducibility checks covered both arms. The synthetic summary for REVE and the power comparator was re-derived from stored records without discrepancy, and the simple-signal and artifact-mask readouts of the real arm were recomputed exactly from cached features; DFA targets were not recomputed from raw EEG. The analysis used Python 3.12.4, NumPy 1.26.4, SciPy 1.13.1, scikit-learn 1.8.0, PyTorch 2.11.0 and MNE 1.11.0.

\section{Results}\label{results}

The first five subsections report the synthetic arm: how well the readout predicts \(H\), whether the prediction depends on it, how it compares with direct measurement, what the vectors retain of window power and what pretraining adds. The last reports the exploratory real-EEG arm.

\begin{figure}[tbp]
\centering
\includegraphics[width=\textwidth]{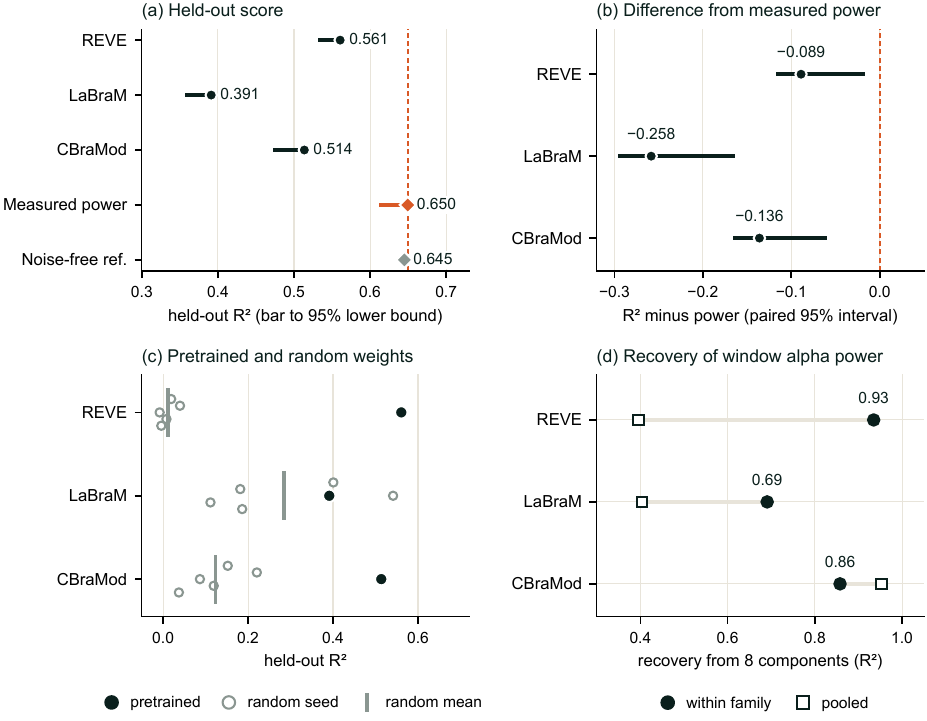}
\caption{\textbf{Synthetic results.} Dashed lines: measured power in (a), no difference in (b).}\label{fig:synthetic-comparators}
\end{figure}

\subsection{Ordered embeddings predict generating \texorpdfstring{\(H\)}{H} in all three encoders}\label{synthetic-results}

The temporal readout predicted \(H\) from all three encoders' sequences. Held-out R² was 0.561 for REVE, 0.391 for LaBraM and 0.514 for CBraMod, with 1-sided 95\% lower bounds of 0.534, 0.360 and 0.476 (Table~\ref{tab:results-1}; Figure~\ref{fig:synthetic-comparators}a). Within each family, only the arrangement of the windows distinguished the five \(H\) conditions. The directly measured power comparator scored 0.650 (Section~\ref{power-results}). Held-out R² is this arm's primary estimand, and we report paired differences from power on the same scale. The bounds resample families within the fixed 24-cell grid and do not cover new signal settings. Each outer fold held out 6 grid cells under the fixed rule of Section~\ref{readout-grouping-and-generalization}, in which amplitude ratio and spatial rank vary together.

\subsection{Rearranging windows removes the prediction}\label{order-results}

To test whether the fitted readout depended on order, we gave it the same windows rearranged. Normalized error increase was 1.246, 0.859 and 1.183 for REVE, LaBraM and CBraMod. The gap between ordered and rearranged predictions widened as \(H\) rose, with specificity slopes of 0.548, 0.423 and 0.512. For example, REVE scored 0.561 on ordered windows and −0.685 after rearrangement, giving an order contribution of 1.246. All three models scored below the training-mean baseline after rearrangement.

Every model met the prespecified criteria on all three estimands. The p-values for all components, and for the power comparator, were the smallest values the resampling can give, so they say nothing about size. The Holm-adjusted intersection--union p was 0.0006 for all three models; the comparator was not part of that correction. In 24 within-family shuffles of the \(H\) labels per model, order contribution and specificity stayed near 0: the largest order contribution was 0.050, against a smallest observed value of 0.859. These tests are pass or fail, so we take the evidence on magnitude from the estimands and their bounds. At \(H\) = 0.5, where the generating order is exchangeable, ordered and rearranged predictions fell within the ±0.03 equivalence margin. For CBraMod and the comparator there was a small positive offset whose interval excludes 0.

\begin{table}[htbp]
\centering
\caption{\textbf{Primary synthetic estimates.} LB: 1-sided 95\% lower bound.}\label{tab:results-1}
\begingroup
\footnotesize
\setlength{\tabcolsep}{3pt}
\renewcommand{\arraystretch}{1.25}
\begin{tabular}{@{}
>{\raggedright\arraybackslash}p{0.21\dimexpr\textwidth-8\tabcolsep\relax} >{\raggedright\arraybackslash}p{0.16\dimexpr\textwidth-8\tabcolsep\relax} >{\raggedright\arraybackslash}p{0.24\dimexpr\textwidth-8\tabcolsep\relax} >{\raggedright\arraybackslash}p{0.16\dimexpr\textwidth-8\tabcolsep\relax} >{\raggedright\arraybackslash}p{0.23\dimexpr\textwidth-8\tabcolsep\relax}@{}}
\toprule
\textbf{Model} & \textbf{I: R² (95\% LB)} & \textbf{O (95\% LB; 98.75\% LB)} & \textbf{S (95\% LB)} & \textbf{\(H\) = 0.5 difference: 90\% interval} \\
\midrule
REVE & 0.561 (0.534) & 1.246 (1.117; 1.076) & 0.548 (0.502) & {[}−0.0040, 0.0141{]} \\
LaBraM & 0.391 (0.360) & 0.859 (0.752; 0.702) & 0.423 (0.377) & {[}−0.0045, 0.0133{]} \\
CBraMod & 0.514 (0.476) & 1.183 (1.055; 1.012) & 0.512 (0.463) & {[}0.0017, 0.0208{]} \\
\midrule
Measured power & 0.650 (0.614) & 1.595 (1.449; 1.395) & 0.649 (0.606) & {[}0.0003, 0.0157{]} \\
Noise-free reference & 0.645 & 1.611 & NA & {[}−0.0004, 0.0194{]} \\
\bottomrule
\end{tabular}
\endgroup
\end{table}

Four further checks behaved as the design requires. Reversing a trajectory left R² unchanged, since lag features are reversal invariant, and circular shifts changed it by no more than 0.010. Keeping more local order recovered more of the lost accuracy: across 4-s, 8-s and 16-s permutation blocks, mean order contribution for REVE fell from 1.246 to 0.550 to 0.205, with the same pattern in the other two models (Table~\ref{tab:results-2}). Pipelines refitted from scratch on rearranged data scored −0.013, −0.015 and −0.015, close to the training-mean baseline. In the table, circular change is ordered R² minus intervention R², with the intervention's MSE averaged over all 59 shifts. These are point estimates with no interval or model comparison.

\begin{table}[htbp]
\centering
\caption{\textbf{Order sensitivities.} Descriptive point estimates.}\label{tab:results-2}
\begingroup
\footnotesize
\setlength{\tabcolsep}{3pt}
\renewcommand{\arraystretch}{1.25}
\begin{tabular}{@{}
>{\raggedright\arraybackslash}p{0.13\dimexpr\textwidth-10\tabcolsep\relax}
>{\raggedright\arraybackslash}p{0.14\dimexpr\textwidth-10\tabcolsep\relax}
>{\raggedright\arraybackslash}p{0.14\dimexpr\textwidth-10\tabcolsep\relax}
>{\raggedright\arraybackslash}p{0.14\dimexpr\textwidth-10\tabcolsep\relax}
>{\raggedright\arraybackslash}p{0.23\dimexpr\textwidth-10\tabcolsep\relax}
>{\raggedright\arraybackslash}p{0.22\dimexpr\textwidth-10\tabcolsep\relax}@{}}
\toprule
\textbf{Model} & \textbf{O, 4-s blocks} & \textbf{O, 8-s blocks} & \textbf{O, 16-s blocks} & \textbf{Circular-shift R² change} & \textbf{Refitted-shuffle mean R²} \\
\midrule
REVE & 1.246 & 0.550 & 0.205 & 0.010 & −0.013 \\
LaBraM & 0.859 & 0.431 & 0.148 & 0.007 & −0.015 \\
CBraMod & 1.183 & 0.513 & 0.186 & 0.005 & −0.015 \\
Measured power & 1.595 & 0.635 & 0.217 & 0.004 & NA \\
\bottomrule
\end{tabular}
\endgroup
\end{table}

\subsection{All three encoders fall below directly measured power}\label{power-results}

Alpha and broadband power reached R² 0.650 and an error increase of 1.595 after rearrangement (Figure~\ref{fig:synthetic-comparators}a,b). All three models scored below it. Paired model-minus-power R² differences, computed after the encoder analyses on identical bootstrap rows, were −0.089 [−0.115, −0.019] for REVE, −0.258 [−0.294, −0.166] for LaBraM and −0.136 [−0.163, −0.061] for CBraMod. All three intervals favored power. Relative to power, held-out \(R^2\) was about 14\% lower for REVE, 40\% lower for LaBraM and 21\% lower for CBraMod. The noise-free amplitude reference reached 0.645 and 1.611, lower in informativeness and higher in order contribution than the power comparator; these are point estimates, not a test.

Power also scored higher at both matched feature counts. We built a second version of the power comparator with as many features as the encoders: the log alpha and log broadband power series of all 19 channels, 38 in all, reduced to 8 principal components. It scored 0.619. We also cut the encoders to 16 features, the number the primary comparator has, and they scored 0.522 for REVE, 0.197 for LaBraM and 0.546 for CBraMod. All six matched differences favored power. The 19-channel power pipeline scored 0.031 below the two-series version despite retaining 96\% of the variance in its eight components. Channel treatment, projection and feature count changed together.

\subsection{Pooled and within-family recovery of alpha power}\label{recovery-results}

REVE was among the two weakest encoders for alpha-power recovery when we pooled windows across families and ranked first when we scored the same predictions within families (Table~\ref{tab:mediation}, Figure~\ref{fig:synthetic-comparators}d). Across 5,760 windows from 96 families, the eight-component probe gave pooled \(R^2\) of 0.396 for REVE, 0.404 for LaBraM and 0.953 for CBraMod. After centering within families, the corresponding scores were 0.935, 0.691 and 0.858. The lag features discard differences in mean level between families, so the within-family scores describe the variation relevant to the temporal readout.

Within-family recovery of both alpha and broadband power ranked the encoders in the same order as prediction of \(H\), with REVE first, followed by CBraMod and LaBraM. This agreement across three encoders is descriptive. Table~\ref{tab:mediation} also reports the best full-dimensional ridge score observed across penalties on the held-out data, without correction for selection. Refits on permuted training labels scored between −0.004 and 0.016.

% --- inlined mediation_table.tex ---
\begin{table}[htbp]
\centering
\footnotesize
\caption{\textbf{Recovery of window log power from frozen vectors.} Within-family and pooled scores (held-out \(R^2\)) use the same fitted eight-component probe. Within-family scoring centers measured and predicted power separately in each family. Full refers to the best ridge score across penalties using all \(d\) dimensions. Var.\ at 8 is the fraction of variance retained by eight components.}
\label{tab:mediation}
\setlength{\tabcolsep}{4pt}
\begin{tabular*}{\textwidth}{@{\extracolsep{\fill}}lrrrrrrrr@{}}
\toprule
& & \multicolumn{2}{c}{Within family (8 PCs)} & \multicolumn{2}{c}{Pooled alpha} & \multicolumn{2}{c}{Pooled broadband} & \\
\cmidrule(lr){3-4}\cmidrule(lr){5-6}\cmidrule(lr){7-8}
Encoder & $d$ & Alpha & Broadband & 8 PCs & Full & 8 PCs & Full & Var.\ at 8 \\
\midrule
REVE & 512 & 0.9349 & 0.8977 & 0.3961 & 0.3966 & 0.2664 & 0.2661 & 0.6670 \\
LaBraM & 200 & 0.6907 & 0.6051 & 0.4038 & 0.7082 & 0.3051 & 0.6461 & 0.7989 \\
CBraMod & 200 & 0.8578 & 0.8535 & 0.9526 & 0.9902 & 0.9688 & 0.9947 & 0.8033 \\
\bottomrule
\end{tabular*}
\end{table}
% --- end mediation_table.tex ---

\subsection{Pretraining contributes unequally across encoders}\label{randinit-results}

To isolate what pretraining contributes, we replaced the pretrained weights with random ones and changed nothing else. Over five initializations each, held-out R² averaged 0.011 for REVE, 0.284 for LaBraM and 0.123 for CBraMod, against 0.561, 0.391 and 0.514 pretrained (Table~\ref{tab:randinit}; Figure~\ref{fig:synthetic-comparators}c). Order contribution and specificity tracked these means. The ranges in the table are the smallest and largest of the five values, a spread and not a confidence interval, and reversal and circular shifts were not tested for the random encoders. Under this 8-component readout, the pretrained score exceeds the random mean by 0.550 for REVE, 0.390 for CBraMod and 0.107 for LaBraM. These are differences in what the readout reaches, not in everything the vectors contain: untrained REVE retains more variance in its first 8 components than pretrained REVE does (0.85 against 0.67), and its information may lie in other directions. All CBraMod seeds scored below its pretrained value, whereas two of LaBraM's five scored above it, with seeds ranging from 0.111 to 0.541.

The random means for LaBraM and CBraMod clear the point-estimate thresholds of 0.10 on informativeness and 0.05 on order contribution with a positive specificity slope, while REVE's clear neither of the first two. Without bounds or tests, these figures do not establish that any random encoder passes the joint rule of Section~\ref{uncertainty-decision-rules-and-reported-scope}. The number of components made little difference to this picture: across k in \{4, 8, 16, 32, 64\} the ranking held, each encoder scored highest at 4 components, and none reached the comparator's 0.650. At 4 components REVE, LaBraM and CBraMod scored 0.575, 0.411 and 0.534, up to 0.021 above the prespecified 8, and at 64 they scored 0.430, 0.313 and 0.395.

% --- inlined randinit_table.tex ---
\begin{table}[htbp]
\centering
\footnotesize
\caption{Pretrained and randomly initialized encoders. Ranges are over 5 seeds.}
\label{tab:randinit}
\setlength{\tabcolsep}{5pt}
\begin{tabular}{llrrr}
\toprule
Encoder & Weights & \(I\) & \(O\) & \(S\) \\
\midrule
REVE & Pretrained & 0.5607 & 1.2457 & 0.5480 \\
 & Random, mean & 0.0109 & 0.0322 & 0.0173 \\
 & Random, range & −0.0081 to 0.0398 & 0.0110 to 0.0693 & 0.0059 to 0.0368 \\
\addlinespace[2pt]
LaBraM & Pretrained & 0.3912 & 0.8594 & 0.4225 \\
 & Random, mean & 0.2843 & 0.5888 & 0.2934 \\
 & Random, range & 0.1115 to 0.5414 & 0.1875 to 1.1634 & 0.1092 to 0.5318 \\
\addlinespace[2pt]
CBraMod & Pretrained & 0.5136 & 1.1826 & 0.5117 \\
 & Random, mean & 0.1232 & 0.2281 & 0.1247 \\
 & Random, range & 0.0372 to 0.2207 & 0.0668 to 0.4717 & 0.0341 to 0.2541 \\
\bottomrule
\end{tabular}
\end{table}
% --- end randinit_table.tex ---

\subsection{Order-free summaries predict real-EEG DFA}\label{real-results}\label{real-null-results}

\begin{figure}[htbp]
\centering
\includegraphics[width=\textwidth]{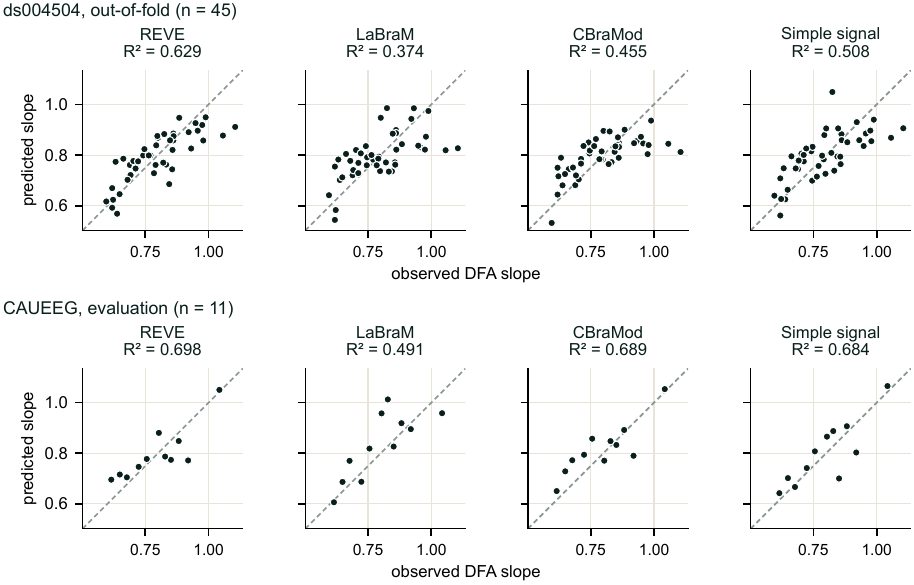}
\caption{\textbf{Predicted against observed DFA slopes.} Order-free ridge pipelines; dashed line: identity.}\label{fig:pred-obs}
\end{figure}

In exploratory analyses of 45 ds004504 participants and 11 CAUEEG evaluation records, order-free bag summaries gave positive held-out \(R^2\) for the DFA exponent in most encoder and readout combinations (Table~\ref{tab:real-scores}, Figure~\ref{fig:pred-obs}). Adding lag features improved none of the six combinations in either full sample. Across the three analysis populations, including the strict-mask subset, means with standard deviations scored above means alone in 16 of 18 encoder pipelines. These comparisons describe point estimates in small samples. Under the strict-mask rule, with 6 evaluation records, one of the six rose: REVE with the ridge readout, from 0.466 to 0.589. Magnitudes were unstable at these sample sizes: under the same rule, LaBraM's ordered ridge score went from 0.272 to −0.702.

Before PCA, we retained channel-specific descriptors for the simple-signal bag and averaged the encoder outputs across channels. For the same readout, the simple-signal bag outscored three of six encoder bags in each full sample and one of six under the strict-mask rule. In ds004504, in the adjusted comparisons REVE minus the simple-signal descriptors was +0.107 in \(R^2\) (individual 95\% bias-corrected and accelerated interval \citep{diciccio1996}, [−0.019, 0.361]), and the simultaneous interval across the three adjusted contrasts \citep{nichols2002} was [−0.117, 0.331] (family-wise \(p=0.414\)). The simultaneous intervals for the other two were [−0.326, 0.122] for LaBraM, at −0.102, and [−0.288, 0.160] for CBraMod, at −0.064; no adjusted contrast excluded 0 after correction. In the full and strict-mask CAUEEG evaluation sets, the adjusted model-minus-signal differences ranged from −0.327 to +0.243. The choice of standardization mattered: with REVE standardized per window rather than per recording, its ridge bag \(R^2\) was 0.630 against 0.629 in ds004504 and 0.279 against 0.466 under the strict mask, and in ds004504 the adjusted difference from the simple-signal descriptors was 0.125, with an individual interval that excluded 0. A positive \(R^2\) also does not show that a pipeline beat shuffled labels: in ds004504, 27 of 60 pipelines met the family-wise threshold of \(p \leq 0.05\) across 1,000 full refits, including every simple-signal bag and ordered pipeline. Under the strict-mask rule, one model bag pipeline (CBraMod with ridge) and one ordered model pipeline (REVE with ridge) passed the family-wise threshold, but no ordered model pipeline reached the 97.5th percentile of its own 200 shuffles.

% --- inlined real_scores_table.tex ---
\begin{table}[htbp]
\centering
\footnotesize
\setlength{\tabcolsep}{3pt}
\caption{\textbf{Real-EEG prediction scores.} Held-out R\textsuperscript{2} for the pooled (means), bag (means and standard deviations) and ordered (bag plus lag features) views. ds004504: 45 participants, pooled out-of-fold. CAUEEG: 65 training and 11 evaluation records; strict mask: 31 and 6. Training-mean baselines: −0.035, −0.068 and −0.089. † family-wise \(p \leq 0.05\) (maximum statistic over the 60 pipelines of each population, 1,000 label permutations with full refits). Counting the shuffled views too, 27, 35 and 7 of 60 pipelines passed.}
\label{tab:real-scores}
\begin{tabular}{llrrrrrrrrr}
\toprule
& & \multicolumn{3}{c}{ds004504} & \multicolumn{3}{c}{CAUEEG} & \multicolumn{3}{c}{CAUEEG strict mask} \\
\cmidrule(lr){3-5}\cmidrule(lr){6-8}\cmidrule(lr){9-11}
Stream & Readout & Pooled & Bag & Ordered & Pooled & Bag & Ordered & Pooled & Bag & Ordered \\
\midrule
REVE & Ridge & 0.300\rlap{\textsuperscript{†}} & 0.629\rlap{\textsuperscript{†}} & 0.349\rlap{\textsuperscript{†}} & 0.300 & 0.698\rlap{\textsuperscript{†}} & 0.674\rlap{\textsuperscript{†}} & 0.287 & 0.466 & 0.589\rlap{\textsuperscript{†}} \\
REVE & RBF & 0.006 & 0.486\rlap{\textsuperscript{†}} & 0.144 & 0.525\rlap{\textsuperscript{†}} & 0.553\rlap{\textsuperscript{†}} & 0.379\rlap{\textsuperscript{†}} & 0.569\rlap{\textsuperscript{†}} & 0.390 & 0.171 \\
LaBraM & Ridge & −0.173 & 0.374\rlap{\textsuperscript{†}} & 0.144 & 0.623\rlap{\textsuperscript{†}} & 0.491\rlap{\textsuperscript{†}} & 0.272 & 0.207 & 0.514 & −0.702 \\
LaBraM & RBF & −0.036 & 0.503\rlap{\textsuperscript{†}} & 0.037 & 0.530\rlap{\textsuperscript{†}} & 0.652\rlap{\textsuperscript{†}} & 0.267 & 0.458 & 0.492 & 0.207 \\
CBraMod & Ridge & 0.197\rlap{\textsuperscript{†}} & 0.455\rlap{\textsuperscript{†}} & 0.039 & 0.473\rlap{\textsuperscript{†}} & 0.689\rlap{\textsuperscript{†}} & 0.493\rlap{\textsuperscript{†}} & −0.050 & 0.711\rlap{\textsuperscript{†}} & 0.336 \\
CBraMod & RBF & 0.260\rlap{\textsuperscript{†}} & 0.367\rlap{\textsuperscript{†}} & 0.085 & 0.281 & 0.501\rlap{\textsuperscript{†}} & 0.154 & 0.207 & 0.502 & 0.160 \\
Simple signal & Ridge & 0.377\rlap{\textsuperscript{†}} & 0.508\rlap{\textsuperscript{†}} & 0.464\rlap{\textsuperscript{†}} & 0.529\rlap{\textsuperscript{†}} & 0.684\rlap{\textsuperscript{†}} & 0.510\rlap{\textsuperscript{†}} & 0.140 & 0.475 & 0.827\rlap{\textsuperscript{†}} \\
Simple signal & RBF & 0.292\rlap{\textsuperscript{†}} & 0.400\rlap{\textsuperscript{†}} & 0.257\rlap{\textsuperscript{†}} & 0.302 & 0.638\rlap{\textsuperscript{†}} & 0.488\rlap{\textsuperscript{†}} & −0.088 & 0.325 & 0.392 \\
Artifact mask & Ridge & −0.043 & −0.048 & −0.217 & 0.012 & −0.009 & 0.047 & −0.082 & −0.061 & −0.059 \\
Artifact mask & RBF & −0.063 & −0.078 & −0.048 & −0.187 & −0.214 & −0.030 & −0.076 & −0.254 & −0.052 \\
\bottomrule
\end{tabular}
\end{table}
% --- end real_scores_table.tex ---

\section{Discussion}\label{discussion}

A temporal readout recovered alpha-amplitude persistence from sequences of independently encoded windows. Measured power gave higher accuracy for all three comparisons. The contribution of pretraining varied across encoders.

\subsection{What the readout recovers from ordered windows}\label{accessible-chronology-is-a-positive-but-bounded-representation-result}\label{where-temporal-information-resides-and-where-it-is-computed}

The controlled experiment isolates the contribution of lag-dependent structure to prediction. Each family supplied the same 60 windows and local vectors under five values of \(H\). Shuffling the vectors reduced prediction accuracy, and readouts refitted on shuffled sequences scored close to the training-mean baseline. Reversal left the lag statistics unchanged by design. The readout thus distinguishes degrees of persistence without reconstructing the sequence or its direction.

\textbf{What the shortfall means.} The generator orders windows by alpha amplitude, making measured power a natural benchmark. Power and the noise-free amplitude reference gave similar point estimates. All three encoders fell below power even though their vectors retained much of the variation in alpha power within families (Table~\ref{tab:mediation}). The gap measures performance after channel averaging and projection. Other pooling or readout choices could recover more.

\textbf{What may explain the differences.} Each encoder processed only 4 seconds at a time, so local sensitivity to alpha activity could account for prediction. REVE standardized each window and channel, which removes absolute amplitude but leaves relative alpha/background structure. Its high within-family and low pooled recovery are consistent with that. Re-encoding all 96 families with a family-global z-score left its pooled recovery at 0.260 for broadband and 0.390 for alpha, as expected if either form of standardization removes differences in level between families. LaBraM's token grid had to be adapted to span the 4-s window, which limits architectural interpretation.

\textbf{What pretraining contributes.} The contribution of pretraining is not shared (Table~\ref{tab:randinit}). Under this 8-component readout, randomization costs REVE 0.550 of its 0.561 and CBraMod 0.390 of its 0.514. For LaBraM the random mean is 0.107 below the pretrained score and the seeds straddle it, so the contribution of pretraining to this encoder is unclear. An untrained architecture can score well on this probe, which is why a score alone is not evidence that pretraining built a temporal representation.

\textbf{What \(H\) is not.} The generating \(H\) is not a DFA exponent measured on the realized signal, so predicting it does not guarantee that an embedding trajectory preserves an envelope exponent, which nonlinear transformations can alter \citep{chen2005}. The experiment addresses lag-dependent organization, with no inference about an arrow of time or asymptotic long memory.

\subsection{What the real recordings show}\label{real-interpretation}\label{real-signal-counterfactuals-require-more-than-preserving-window-identity}\label{measurement-eligibility-and-stability-are-part-of-the-real-data-question}

In real EEG, a readout could predict the measured DFA exponent without knowing which window came first. Unlike the synthetic families, participants differed in their spectra and amplitude distributions. Means and standard deviations can capture these differences even after shuffling. In the adjusted comparisons, none of the REVE, LaBraM and CBraMod differences from the simple-signal descriptors in ds004504 was reliably different from zero, in intervals that held the out-of-fold predictions fixed. In CAUEEG the adjusted LaBraM contrast changed sign between the 11 evaluation records and the 6 strict-mask records, and unique individuals were unverified.

Other explanations remain open. The standard deviation of window vectors ignores order but can still reflect temporal structure, because the spread of 4-s averages depends on envelope correlation at scales inside the DFA fitting range. Diagnosis, age and the signal-to-noise ratio of the alpha peak could each predict both the spectra and the exponent; we adjusted for none of them, and the label shuffles were not stratified by diagnosis. The ordered view has 80 features against 16 for the bag, with 45 participants in ds004504, so the absence of a gain may reflect dimension rather than order.

The target also has measurement limits. No cohort passed both the count and stability requirements, and eligibility selected recordings with a posterior alpha peak and little masking. Repeated-session work also shows that envelope-scaling reliability depends on recording state \citep{nikulin2004}. Stable finite-range slopes also admit influences from trends and nonstationarity \citep{hu2001,chen2002}, and a straight fluctuation curve over a finite range does not establish long memory \citep{maraun2004}. Testing the preservation of natural envelope chronology calls for a different intervention design.

\subsection{What this means for a neuroscience study}\label{practical-guidance}

In this test the vectors retained order information. A readout could follow how alpha amplitude was arranged, but less faithfully than by measuring power in each window directly. With the sequence kept, held-out \(R^2\) was about 86\% of that of power for REVE, 79\% for CBraMod and 60\% for LaBraM. These figures describe one synthetic test and one readout, not a general rate of loss.

For a researcher, the useful question is therefore not whether a foundation model is good, but what the study's measure depends on. If it depends on average power or spectrum within a window, nothing about the arrangement of windows is needed, and the embeddings should be compared with band power computed on the same data. A measure that depends on the memory of the rhythm, whether a strong stretch tends to be followed by another, is different. Two recordings can have the same average alpha power and differ only in this arrangement, and averaging their window vectors discards it for any encoder. For bursting, persistence or a DFA exponent, the vectors should therefore reach the readout in sequence, and the measure computed directly on the signal should be reported beside the model result, because a readout that follows the order may still follow it less well than the signal does. When the relevant property cannot yet be named, a good score alone does not show where it comes from, since a probe can compute a property as well as find it. A simple signal baseline and an untrained copy of the encoder help to separate what pretraining added from what the signal, the architecture and the readout already supply. These suggestions follow from the design of this study and have not been tested on diagnosis or treatment outcomes. The advice to keep the sequence rests on the synthetic order parameter; for real-EEG DFA, ordered summaries here mostly scored below order-free ones.

\subsection{Implications for evaluating EEG representations}\label{pooling-and-probe-choice-determine-what-the-test-can-reveal}\label{missing-comparisons-and-design-limits-constrain-the-practical-claim}

An EEG representation should be evaluated together with its extraction and readout procedure. Mean pooling of independently encoded windows removes their order, while a contextual encoder could compute relationships before pooling. Tang et al.'s feature probes and representation-space erasure address another part of this problem \citep{tang2026}. Our results concern independently extracted local vectors and an external temporal readout.

Probe design affects the comparison as well. In real EEG, the simple-signal features retained channel-specific descriptors before projection, while the embeddings were channel averaged. Adding lag features increased the real readout dimension from 16 to 80. A different projection, channel treatment or probe could change performance, consistent with the dependence of probing results on both representations and readouts \citep{hewitt2019}.

\textbf{What we recommend.} Report a directly measured feature baseline alongside representation decoding, with uncertainty on their paired difference. Report how much of that baseline's signal property the vectors carry, separately within and between recordings or families, and what the untrained architecture scores, because neither follows from the probe score. Check each encoder's input transform against its released code before comparing models. Claims about temporal information should state which target was predicted, how much temporal context the encoder received, how its outputs were combined, and what an order intervention changed. Testing physiological chronology will require an independent sample, a qualified target and an order manipulation that preserves the relevant signal properties.

\textbf{Scope.} The study used one generator, one montage and one window duration. The synthetic intervals resample families within the fixed signal grid, so they do not cover new signal settings. Pretraining-corpus overlap does not arise for the synthetic windows, which come from our own generator, and Section~\ref{real-prediction-methods} reports the check for the real cohorts. Inputs were limited to 1--45 Hz, narrower than the bands reported for pretraining: 0.5--99.5 Hz for REVE, 0.1--75 Hz for LaBraM and 0.3--75 Hz for CBraMod \citep{elouahidi2025,jiang2024,wang2025}. Untrained encoders were run for the synthetic arm only, five initializations each (Table~\ref{tab:randinit}). A next step is to test whether longer encoder contexts improve recovery of persistence when the underlying windows are held fixed.

\section{Conclusion}\label{conclusion}

A temporal readout predicted the generating \(H\) from sequences of frozen REVE, CBraMod and LaBraM vectors. With the same windows and lag statistics, directly measured power scored higher than all three. REVE was among the two weakest encoders for pooled alpha-power recovery but ranked first within families, illustrating why evaluations of temporal features should measure recovery at the scale the readout uses. For both REVE and CBraMod, the pretrained model outscored all five random initializations. For LaBraM, the random scores spanned the pretrained result.

In the exploratory real-EEG analyses, order-free summaries often predicted the measured DFA exponent. Adding lag features improved no encoder's score in either full sample. In ds004504, all simultaneous intervals for the adjusted encoder comparisons with simple-signal descriptors included zero. The CAUEEG comparisons were descriptive. To test whether prediction depends on order, we propose holding the windows fixed, varying their arrangement and comparing the resulting predictions with a direct signal measurement.

\section*{Acknowledgments}\label{acknowledgments}

The authors thank the developers of REVE, LaBraM and CBraMod for releasing pretrained weights, and the CAUEEG, OpenNeuro and BrainLat teams for maintaining the clinical EEG datasets analyzed here.

\subsection*{Use of generative AI}

OpenAI Codex, Anthropic Claude and Moonshot Kimi were used for code development and analysis support, language editing, and source and consistency review. No AI-generated data were used and no AI system is an author. The authors verified the analyses, references and final interpretation.

\section*{Data availability}\label{information-sharing-statement}

The source cohorts are described by \citet{kim2023,miltiadous2023,prado2023}. ds004504 is publicly available from \href{https://openneuro.org/datasets/ds004504}{OpenNeuro}. BrainLat is available through Synapse subject to its access conditions. CAUEEG is available on request from its \href{https://github.com/ipis-mjkim/caueeg-dataset}{official provider}, not as an unrestricted public download. Third-party data and checkpoints must be obtained from their original providers subject to applicable terms; the source package accompanying this article does not redistribute EEG arrays, participant embeddings or model weights. We did not record the OpenNeuro version string for ds004504, the BrainLat Synapse release or the CAUEEG download date, and we do not reconstruct them here; the OpenNeuro record for ds004504 currently shows version 1.0.9.

The \href{https://github.com/MarziehzZare/eeg-fm-window-order}{project repository} provides the analysis code, synthetic signal generator, protocols, aggregate results, synthetic fold assignment, ds004504 fold indices and source manifests. The corrected results supersede the 9 December 2026 version, which predates the input scaling used here for LaBraM and CBraMod. On acceptance we will deposit these materials under a versioned DOI with an open licence. The repository includes all three real-EEG preprocessing modules, verified against the SHA-256 hashes in the original analysis manifest. We have not verified end-to-end regeneration from raw recordings using this package. We withhold the CAUEEG split under the provider's access terms, so the partition cannot be reconstructed from the deposit alone.

\section*{Statements and Declarations}\label{statements-and-declarations}

\subsection*{Funding}

This research received no external funding and was self-funded by the authors.

\subsection*{Competing interests}

M.Z. and S.Z. are affiliated with NeuroGenis Inc., which may have a commercial interest in EEG-based biomarker technology related to this work. The authors declare no other competing interests.

\subsection*{Ethics approval, consent and secondary-data use}

This study combines algorithmically generated synthetic signals with secondary analysis of previously collected EEG. No new participants were recruited for these analyses. Collection of ds004504 was approved by the Scientific and Ethics Committee of AHEPA University Hospital, Aristotle University of Thessaloniki (protocol 142/12-04-2023), and informed consent was obtained from all participants \citep{miltiadous2023}. BrainLat data were approved for collection and sharing by the institutional ethics board of each recruitment site, in compliance with the Declaration of Helsinki, with written consent from participants or, where necessary, a legal representative; the site reference codes are listed by \citet{prado2023}. CAUEEG was collected at Chung-Ang University Hospital, and the study describing it was approved by the hospital's Institutional Review Board (registration no.\ 2009-005-19331); that publication does not report consent procedures \citep{kim2023}. Access was obtained from each provider under its terms: ds004504 is publicly available from OpenNeuro, BrainLat was obtained through Synapse, and CAUEEG was provided by its maintainers on request. No additional institutional ethics approval was required for this secondary analysis of previously collected recordings.

\subsection*{Author contributions}

\textbf{M.Z.:} conceived the study, designed the synthetic protocol and the exploratory real-EEG comparisons, directed methodology and software development, performed the analyses, interpreted the results, and wrote and revised the manuscript. \textbf{S.Z.:} reviewed and refined the study, and reviewed and edited the manuscript. Both authors accept responsibility for the accuracy, integrity and originality of the work.

\Needspace{6\baselineskip}

\end{document}